\documentclass[12pt]{article}

\usepackage{geometry}
\usepackage[singlespacing]{setspace}
\usepackage{amsmath}
\usepackage{amssymb}
\usepackage{mathptmx}

\usepackage{graphicx}
\graphicspath{{Fig/}}
\usepackage{xcolor}
\usepackage{booktabs}
\usepackage{caption}
\usepackage{enumitem}
\usepackage[most]{tcolorbox}
\usepackage{tikz}
\usetikzlibrary{arrows.meta}

\usepackage{natbib}
\setcitestyle{authoryear,open={(},close={)}}
\usepackage{hyperref}
\hypersetup{
  colorlinks = true,
  urlcolor   = black,
  linkcolor  = black,
  citecolor  = black
}

\title{
\vspace{-0.7em}
Doubt Where Doubt Is Due: Metacognitive AI and the Use of Peer Information in Collective Decisions}

\author{
Xiang (Charlie) Cheng\thanks{Robert H. Smith School of Business, University of Maryland. Emails: \href{mailto:xccheng@umd.edu}{xccheng@umd.edu}; \href{mailto:eaman@umd.edu}{eaman@umd.edu}; \href{mailto:sviswan1@umd.edu}{sviswan1@umd.edu}.} \\ {\normalsize University of Maryland}
\and Eaman Jahani\footnotemark[1] \\ {\normalsize University of Maryland} \\ {\normalsize and MIT IDE}
\and Siva Viswanathan\footnotemark[1] \\ {\normalsize University of Maryland}
}

\date{\vspace{1em} \normalsize Updated: 30 Dec 2026}

\begin{document}

\maketitle
\vspace{-1em}
\begin{abstract}
\noindent
Organizations often make their consequential decisions collectively.
However, groups often fail to realize the potential of their members' knowledge.
One reason is the misalignment between members' competence and confidence in their answers.
Prior research shows that an AI can improve collective decisions by giving a recommendation to a group.
Less is known about settings where the members do not want a recommendation from an AI or the AI cannot give a reliable one.
We study an AI that questions a member's reasoning without giving a recommendation, referred to as metacognitive AI.
In a preregistered experiment, participants solve a judgment task with a known correct answer, are randomly assigned to converse with a metacognitive AI or to answer a fixed set of templated questions, and review two peers' answers before submitting their final answer.
We find that the metacognitive AI leads participants to doubt where doubt is due: relative to the templated questions, it lowers confidence among participants whose initial answer is incorrect, but we detect no such effect among those whose initial answer is correct.
Participants with an incorrect initial answer who converse with the AI also become better at evaluating their peers' answers and detecting incorrect rationales: when one peer is correct and the other is not, they find the incorrect peer's rationale less convincing and adopt the correct peer's answer more often.
The AI improves the accuracy of their final decisions when the peer signals are not too strong.
Practically, our findings suggest that organizations can embed a metacognitive AI in collective decision processes to help members make better use of one another's knowledge.

\end{abstract}

\section{Introduction}

Organizations often make their consequential decisions collectively.
The rationale is that groups can pool the knowledge of members, potentially reaching better decisions than any single member would reach alone \citep{hong_groups_2004, woolley_evidence_2010}.
However, groups often fail to realize this potential, one major reason being the misalignment between members' confidence and their competence \citep{koriat_when_2012}.
Members who are confident in an incorrect judgment tend to be immune to the positive influence of their peers \citep{bonaccio_advice_2006}.
In light of these issues, organizations have been deploying AI to improve collective decisions.
A pressing managerial concern is how to use AI to help groups reach better decisions.

Prior research offers considerable guidance on one use of AI, in which the AI gives a recommendation to a group, and shows that such recommendations can improve collective decisions \citep{groh_deepfake_2022, zercher_how_2026}.
However, there is less insight into many collective settings where the members do not want a recommendation from the AI or the AI cannot give a reliable one.
Such settings may arise, for instance, when the members want to keep control over the decision and not rely on AI \citep{dietvorst_overcoming_2018}, or when a decision is complex and uncertain \citep{dellacqua_navigating_2023}.
In these settings, an AI can still question a member's reasoning without giving a recommendation \citep{danry_dont_2023, tankelevitch_metacognitive_2024}, hereafter referred to as \textit{metacognitive AI}.
There is thus a need to examine whether a metacognitive AI can improve collective decisions.

The impact of metacognitive AI on collective decisions is uncertain, as existing research offers competing predictions.
On the one hand, a metacognitive AI could improve collective decisions by improving members' metacognition, that is, their ability to assess whether their own judgment is correct \citep{fleming_relating_2010}.
When asked to explain and examine the reasoning behind a judgment, a member whose judgment is incorrect may find that their reasoning does not hold and become less confident \citep{rozenblit_misunderstood_2002, fernbach_political_2013}, whereas a member whose judgment is correct has less reason to doubt it.
As a result, confidence would become better aligned with competence, and
better-aligned confidence would in turn improve how members use the judgments of their peers.
A member who is confident in an incorrect judgment tends to disregard their peers' judgments \citep{rollwage_confidence_2020}.
In contrast, a member who has come to doubt that judgment has a reason to consider the peers' judgments carefully and to adopt a better one.
A metacognitive AI could thereby help a group make better use of the knowledge of its members.

On the other hand, a metacognitive AI, by design, does not indicate which judgment is correct, and for this reason the benefits described above may not materialize.
For one, it questions every member, whether the member's judgment is correct or not. As a result, a correct member could lose confidence simply from being questioned.
In addition, a member who comes to doubt their own judgment is not told which peer to trust.
Such a member may become more willing to follow any peer, whether or not the peer is correct, without becoming better at evaluating the peers' judgments.
Since the peers can be incorrect as well, the effect of a metacognitive AI may vary with the peer information that a member receives.

Hence, a first-order question is whether a metacognitive AI improves how members use the judgments of their peers and, if so, under what conditions and through what mechanisms.
We examine this main guiding question with three specific research questions.
First, does questioning by a metacognitive AI lead members to doubt where doubt is due, that is, to lose confidence in an incorrect judgment and keep it in a correct one?
Second, does questioning by the AI lead members to evaluate the judgments of their peers more effectively, or simply to follow them more often?
Third, does the AI improve the accuracy of members' final judgments, and does its effect depend on the peer information that members receive?

To address these questions, we conduct a preregistered, randomized online experiment.
Participants solve a judgment task with a known correct answer. They first provide their initial answer along with their confidence in that answer.
Before receiving the peer answers to the same task, participants are randomly assigned to one of two conditions.
In the treatment condition, they converse with a metacognitive AI, which asks adaptive follow-up questions about their reasoning.
The AI, based on a large language model (LLM), is not given the correct answer and is instructed not to suggest one.
In the control condition, they answer a fixed set of templated questions, which ask for the main reason behind their answer and for a counterargument.
These questions follow established reflection prompts \citep{lord_considering_1984} and therefore provide a strong baseline for assessing the impact of metacognitive AI.
At the end of this preparation stage, participants confirm or switch their answer and report their confidence again.
Each participant then reviews the answers and written rationales of two peers, rates how convincing each rationale is, and submits a final answer.

To examine how the impact of metacognitive AI depends on peer information, we also vary the correctness of the two peers' answers (hereafter referred to as the \emph{peer signal}).
A participant whose initial answer is incorrect (an \emph{initially incorrect} participant) is randomly assigned, with equal probability, to see one correct and one incorrect peer (the \emph{conflicting signal}), two incorrect peers who share the same answer (the \emph{coherent incorrect signal}), or two correct peers (the \emph{coherent correct signal}).
A participant whose initial answer is correct (an \emph{initially correct} participant) receives only the coherent incorrect signal, under which we test whether the AI leads these participants to abandon their correct initial answer.

Our results provide several insights.
First, we find that the metacognitive AI leads participants to doubt where doubt is due.
In particular, among initially incorrect participants, confidence in the initial answer falls further with the AI than with the templated questions.
We do not detect such a difference among initially correct participants, even though the AI also questions these participants.

Second, our results indicate that conversing with the AI leads initially incorrect participants to evaluate their peers' answers more effectively, and not simply to follow them more often.
In particular, under the conflicting signal, they rate the incorrect peer's rationale as less convincing and adopt the correct peer's answer more often than participants who answer the templated questions.
Interestingly, under the coherent incorrect signal, they abandon their initial answer more often than participants who answer the templated questions, yet they are no more likely to adopt the incorrect answer that their peers share.
Instead, they more often submit a third answer that differs from both, which suggests that they doubt their peers' answer as well as their own.
Among initially correct participants, we do not detect a difference between the two conditions in how often they keep their initial answer.

Third, the effect of the AI on the accuracy of final answers depends on the peer signal that participants receive.
Because the AI leads initially incorrect participants to adopt the correct peer's answer more often under the conflicting signal, it also makes their final answers more accurate.
This improvement is, however, not observed under the two coherent signals.

These findings have theoretical and practical implications.
First, we contribute to the literature on human-AI collaboration. Existing research mostly studies AI systems that supply recommendations \citep{vaccaro_when_2024, tessler_ai_2024}. We complement this literature by examining the effect of an AI that only asks questions without providing any recommendations.
Second, we add to the literature on collective decision making.  Prior studies highlight that the outcome of a group depends not only on whether its members hold the correct judgment, but also on whether the group can identify who holds it \citep{davis_group_1973, kerr_group_2004}. We propose and validate a less studied intervention, conversing with a metacognitive AI, and show that it helps a group do so by enabling members to make better use of others' judgment.
For practice, our results suggest that organizations can embed in their collective processes an AI that asks reflective questions but does not supply recommendations. Such an AI assistant is most useful for members who hold the wrong judgment but have access to the correct judgment through their peers.

\section{Related Literature and Conceptual Background} \label{sec:lit}

Our work relates to three streams of research.
The first stream studies why groups fail to realize their potential.
A group's accuracy depends not only on whether any of its members holds the correct answer, but also on whether it can identify the members who hold it \citep{davis_group_1973, kerr_group_2004}.
A person who is more confident in their own judgment relies less on advice \citep{bonaccio_advice_2006} and processes less of the subsequent evidence against that judgment \citep{rollwage_confidence_2020}.
Therefore, whether a group benefits from its members' knowledge depends on how closely confidence aligns with competence among the members.
Group discussion is more likely to improve accuracy when the more accurate members are also the more confident ones \citep{silver_wise_2021}.
We complement this stream by examining an intervention that takes place before members interact with peers, and by measuring how it changes members' confidence and their use of peer information.

The second stream studies how AI changes decision making.
Most of this work concerns AI that gives a recommendation or produces content.
Teams that collaborate with an AI holding all of the task information decide more accurately than human teams, whereas teams whose AI holds only part of this information do not \citep{zercher_how_2026}.
A growing body of work studies AI that does not recommend an answer.
For individuals, an AI that asks questions improves the ability to detect logically flawed statements \citep{danry_dont_2023}.
For groups, such AI can improve the discussion itself. For example, an LLM facilitator increases the information that members share \citep{alsobay_bringing_2025}, and reflecting with a non-directive AI before the discussion raises the quality of the deliberation \citep{li_improving_2026}.
A better discussion, however, does not necessarily lead to a better decision, as the same LLM facilitator does not significantly change the group's final decision \citep{alsobay_bringing_2025}.
One possible reason is that even when information is shared, each member still has to choose between keeping their own answer and adopting that of another member, a choice that depends on their confidence in their own answer \citep{bonaccio_advice_2006}.
We extend this stream by examining how an AI that only asks questions changes a member's confidence and consequently their use of their peers' answers.

The third stream studies metacognition, that is, a person's monitoring and control of their own thinking \citep{tankelevitch_metacognitive_2024}.
Since people are often overconfident in their answers, a substantial literature asks people to examine a belief before they rely on it.
\cite{rozenblit_misunderstood_2002} and \cite{fernbach_political_2013} show that asking people to explain a belief that they cannot fully justify can lower their confidence in that belief.
As an alternative approach, \cite{lord_considering_1984} show that asking people to consider the opposite of a belief reduces bias in their judgments.
A common feature of these approaches is that the questions involved in these interventions are fixed in advance and do not adjust to an individual's reasoning.
A metacognitive AI differs from these interventions in that it asks follow-up questions about the particular reasons that a member gives.
Because its questions target the reasoning that a member actually relies on, it may reduce overconfidence more effectively than these static approaches.
However, a metacognitive AI questions every member without being told whose answer is correct, so it could also lower the confidence of a member who is right to be confident.
We add to this stream by comparing a metacognitive AI with a fixed set of templated questions and testing whether it lowers confidence more effectively and selectively, that is, among members with an incorrect answer but not among those with a correct one.

\section{Experimental Design} \label{sec:design}

In our experiment, each participant makes an individual decision that is framed in a group context.
Each participant first works alone and then reviews the written responses of two peers who completed the task earlier, without a live discussion.
Because these responses are collected in advance, we can randomize the correctness of peers' answers.

\subsection{Task and Procedure} \label{ssec:task}

Each participant solves a Bayesian base-rate problem with a single known correct answer.
The box below shows the task as participants see it.\footnote{The disorder and all statistics in the task are hypothetical.}
% The correct answer is 20 percent.

\begin{tcolorbox}[
    enhanced,
    colframe=black,
    colback=gray!10,
    fonttitle=\bfseries,
    sharp corners=all,
    title=Judgment Task,
    width=\textwidth,
    boxrule=1pt,
    left=5pt,
    right=5pt,
    top=5pt,
    bottom=5pt,
    breakable
]
\setstretch{1}\setlength{\parskip}{4pt}
 A blood disorder called Veltman syndrome affects $10\%$ of the adult population in a certain region. A new screening test has been developed to detect Veltman syndrome. Clinical trials have established the following:
\begin{itemize}
\item If a person has Veltman syndrome, the test will correctly return a positive result $90\%$ of the time.
\item If a person does not have Veltman syndrome, the test will incorrectly return a positive result $40\%$ of the time.
\end{itemize}
A randomly selected adult from this region takes the test and receives a positive result.

\textbf{What is the probability that this person actually has Veltman syndrome?}

 Please enter your answer as a whole-number percentage from $0$ to $100$.

\textbf{How confident are you that your answer is correct?}

Here, confidence means: ``the probability that my chosen answer is correct.'' Because this is an open-ended question, enter a number from $0$ to $100$.
\end{tcolorbox}

\begin{figure}[t]
\centering
\caption{Experimental Procedure}
\smallskip
\resizebox{\textwidth}{!}{%
\begin{tikzpicture}[
  >={Stealth[length=2.2mm]},
  font=\fontsize{11}{13}\selectfont,
  box/.style={draw, rounded corners=3pt, align=center, inner sep=4pt},
  main/.style={box, minimum height=2.0cm},
  arm/.style={box, minimum width=3.5cm, minimum height=0.95cm},
  hdr/.style={font=\fontsize{11}{13}\selectfont\bfseries},
  note/.style={font=\fontsize{10}{12}\selectfont\itshape}
]
  \def\colI{0}\def\colP{3.9}\def\colC{7.65}\def\colS{11.75}\def\colF{15.4}
  \def\rowU{0.85}\def\rowD{-0.85}
  \node[hdr] at (\colI,1.6) {Initial Stage};
  \node[hdr] at (5.775,1.6) {Preparation Stage};
  \node[hdr] at (\colS,1.6) {Peer-Review Stage};
  \node[hdr] at (\colF,1.6) {Final Stage};
  \node[main, text width=2.8cm] (s1) at (\colI,0) {Read the task and provide an initial answer and confidence};
  \node[arm] (pu) at (\colP,\rowU) {Metacognitive AI};
  \node[arm] (pd) at (\colP,\rowD) {Templated questions};
  \node[note] at (\colP,0) {(randomized)};
  \node[main, text width=2.8cm] (cf) at (\colC,0) {Confirm or switch the answer and report confidence};
  \node[main, text width=3.4cm] (soc) at (\colS,0) {Review the answers and rationales of two peers and rate each rationale};
  \node[main, text width=2.3cm] (fv) at (\colF,0) {Provide a final answer};
  \draw[->] (s1.east|-pu) -- (pu.west);
  \draw[->] (s1.east|-pd) -- (pd.west);
  \draw[->] (pu.east) -- (cf.west|-pu);
  \draw[->] (pd.east) -- (cf.west|-pd);
  \draw[->] (cf.east) -- (soc.west);
  \draw[->] (soc.east) -- (fv.west);
\end{tikzpicture}}
\vspace{-0.5em} \begin{flushleft}
\footnotesize \parbox{1.0\linewidth}{
\textit{Notes.} The correctness of the two peers' answers is randomized for initially incorrect participants. Initially correct participants see two incorrect peers.}
\end{flushleft}
\label{fig:design}
\end{figure}
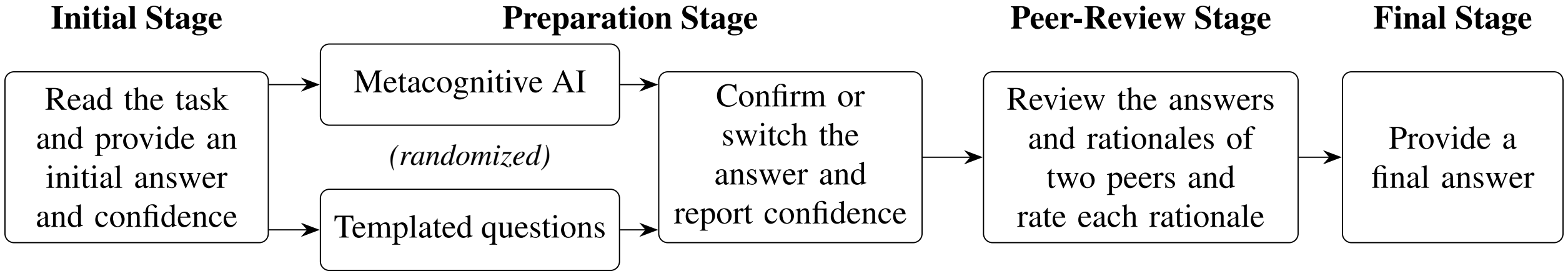

The experiment proceeds in four stages, as shown in Figure~\ref{fig:design}.
In the initial stage, the participant reads the task and submits an initial answer and a confidence rating from 0 to 100.
In the preparation stage, the participant is randomly assigned either to converse with the metacognitive AI or to answer the templated questions.
The participant then confirms or switches their initial answer and reports their confidence again.
In the peer-review stage, the participant reviews the answers and written rationales of two earlier participants and rates how convincing each rationale is.
In the final stage, the participant submits a final answer and completes an exit survey.

Participants are asked to approach the final answer as if they were deciding together with these two peers.
The bonus, however, depends only on whether a participant's own final answer is correct, which gives participants an incentive to adopt a peer's answer only when they believe that it is more likely to be correct than their own.
Before the task, participants pass a comprehension check on the procedure, on the basis for the bonus, and on the source of the two peer responses.
The instructions that precede the initial answer are identical in the two conditions and do not describe the preparation stage.

\subsection{Treatment and Control Conditions} \label{ssec:conditions}

Participants are randomly assigned to one of the two conditions with equal probability.
The two conditions differ only in the preparation stage.
In the treatment condition, the participant converses with the metacognitive AI.
The AI first asks for the main reason behind the participant's answer and then asks adaptive follow-up questions, one question per turn.
It formulates each follow-up question by drawing on six categories of Socratic questions \citep{degen_resurrecting_2025}: clarification, assumptions, reasons and evidence, alternative viewpoints, implications, and questions about the reasoning process itself.
We implement the AI with an LLM (GPT-4o) governed by a system prompt, following \citet{degen_resurrecting_2025}.
The system prompt contains the task description, without which the AI could not interpret the quantities that a participant mentions or keep its questions on the task.
A question from the AI can therefore refer to a number that the task provides.
The system prompt includes the participant's initial answer without indicating whether it is correct.
The prompt does not state the correct answer or contain any information about the task beyond the description that the participant also sees.
It instructs the AI not to give suggestions, opinions, or recommendations about the answer, not to introduce new arguments or evidence, and not to give hints (see Appendix~\ref{app:materials}).
The system prompt instructs the AI to ask at most six questions, and the conversation ends automatically if it reaches seven minutes.

In the control condition, the participant answers two templated questions, which are identical for all participants and do not adapt to what a participant writes.
The first question, which is also the AI's opening question, asks for the main reason behind the participant's answer, and the second asks how someone who disagrees with this answer would argue against it.
The two conditions therefore begin in the same way and differ in what follows, with one fixed question on the opposing view in the control condition and adaptive follow-up questions in the treatment condition.
Both templated questions build on established reflection prompts, as justifying an answer improves performance on reasoning problems \citep{isler_activating_2020} and considering reasons against it is a common way to counter overconfidence and bias \citep{koriat_reasons_1980, lord_considering_1984}.
They therefore provide a strong baseline for assessing the impact of the metacognitive AI.

\subsection{Peer Signals} \label{ssec:signals}

The peer signal takes one of three forms, depending on the correctness of the two peers' answers.
Under the conflicting signal, one peer is correct and the other is incorrect.
Under the two coherent signals, the peers agree with each other, either on the same incorrect answer (the coherent incorrect signal) or on the correct answer (the coherent correct signal).

The peer responses are real answers and written rationales from participants in earlier pilot rounds.
Correct responses are drawn at random from a pool of ten.
Incorrect responses are drawn at random from a pool of ten pairs, where the two responses in a pair come from different participants and reach the same incorrect numerical answer through different reasoning.
Participants under the coherent incorrect signal see both responses in a pair, whereas those under the conflicting signal see one response from a pair together with a correct response.
In either case, we use only pairs whose answer differs from the participant's own initial answer, so that adopting a peer's answer can always be distinguished from keeping one's own.
The two responses appear in random order.

The assignment of the signals depends on the correctness of the participant's initial answer, which we use as a proxy for competence on the task.
An initially incorrect participant is randomly assigned to one of the three signals with equal probability.
An initially correct participant receives only the coherent incorrect signal.
The peer signal is independent of whether a participant converses with the AI or answers the templated questions.
The combination of initial correctness and peer signal yields four cells, which are summarized in Table~\ref{tab:sample}.

\begin{table}[t] \small
\centering
\caption{Analysis Sample}
\label{tab:sample}
\begin{tabular}{llccc}
\toprule
Initial answer & Peer signal & Control & Treatment & Total \\
\midrule
Incorrect & Conflicting (one correct and one incorrect peer) & 334 & 324 & 658 \\
Incorrect & Coherent incorrect (two incorrect peers, same answer) & 346 & 324 & 670 \\
Incorrect & Coherent correct (two correct peers) & 328 & 344 & 672 \\
Correct & Coherent incorrect (two incorrect peers, same answer) & 163 & 155 & 318 \\
\bottomrule
\end{tabular}

\end{table}

For initially incorrect participants, the conflicting and the coherent incorrect signals allow us to distinguish whether a participant who comes to doubt their answer simply follows the peers or evaluates their answers.
Under either possibility, participants in the treatment condition should adopt the correct peer's answer more often than those in the control condition under the conflicting signal.
The two possibilities differ in their predictions for incorrect answers.
If the metacognitive AI simply makes participants more likely to follow their peers, those in the treatment condition should also adopt an incorrect peer's answer more often, under both signals.
If the AI instead leads participants to evaluate their peers' answers more effectively, they should not adopt an incorrect peer's answer more often under either signal.
The coherent correct signal, in turn, tests whether the AI helps initially incorrect participants adopt the correct answer when both peers already agree on it.

For initially correct participants, we test whether the AI leads them to abandon a correct answer.
The coherent incorrect signal presents the strongest challenge to their answer, because both peers agree on an incorrect answer.

\subsection{Participants and Incentives} \label{ssec:sample}

We recruit participants from Prolific.
Eligible participants are adults who are fluent in English.
Each participant receives a fixed payment of \$1.50 and a bonus of \$1.50 for a correct final answer.
A total of 2,769 participants submit an initial answer, 1,386 in the control condition and 1,383 in the treatment condition.
Of these participants, 2,461 complete the study, and the completion rate does not differ significantly between the two conditions ($p=0.72$).

We state before the task that outside AI tools are prohibited, and we detect their use through three safeguards, which flag a pasted passage from outside the study, a check phrase, or a decoy answer.
A concealed message in the task instructs an outside AI tool to return the check phrase and the decoy answer.
We exclude participants whom we identify as having used outside AI tools, as well as participants who do not complete the full study. 
The analysis sample contains 2,318 participants, 1,171 in the control condition and 1,147 in the treatment condition.
The share of participants whom we identify as having used outside AI tools does not differ significantly between the two conditions ($p=0.19$).

Table~\ref{tab:sample} reports the analysis sample by cell.
Only 13.7 percent of participants give a correct initial answer.
The two conditions are balanced on initial correctness, time to the initial answer, comprehension-check attempts, and demographics.
Initial confidence is 3.0 points higher in the treatment condition ($p=0.014$).
We therefore also report estimates that control for initial confidence.

\subsection{Measures and Estimation} \label{ssec:estimation}

The primary outcome is \emph{final-answer accuracy}, an indicator that the final answer equals the correct answer.
We use three further sets of outcomes.

The first set measures confidence, which participants report at the initial stage and again after preparation, on a scale from 0 to 100, as the probability that their answer is correct.
After preparation, a participant who keeps the initial answer reports confidence in that answer again.
A participant who switches reports two values, the confidence in the new answer and the confidence still assigned to the initial answer.
Because the two answers cannot both be correct, the survey requires these values to sum to at most 100, and the sum can be lower if the participant believes that neither answer may be correct.

We construct two measures from these reports.
The \emph{change in confidence in the initial answer} is the confidence assigned to the initial answer after preparation minus the initial confidence.
The \emph{change in confidence in the current answer} is the confidence in the answer held after preparation, which is the new answer for a participant who switches, minus the initial confidence.
The two measures are identical for a participant who keeps the initial answer.
For a participant who switches, high confidence in the new answer leaves less room for confidence in the initial answer, so the first measure partly reflects answer-switching itself.
We therefore report both measures.

The second set measures answer-switching.
\emph{Answer-switching during preparation} is an indicator that the answer after preparation differs from the initial answer.
We also compare the final answer with the initial answer and the peers' answers, and we classify each participant into one of four mutually exclusive categories: the participant keeps the initial answer, adopts a correct peer's answer, adopts an incorrect peer's answer, or gives another answer, which differs from the initial answer and from both peers' answers.

The third set contains the convincingness ratings from the peer-review stage, in which the participant rates how convincing each peer's rationale is on a five-point Likert scale.

Because the AI assignment is randomized and the peer signal is independent of it, the difference between the two conditions within a cell identifies the effect of the metacognitive AI, relative to the templated questions, for that cell.
We estimate each effect as the coefficient on the treatment indicator in a linear regression of the outcome on that indicator, without controls and with heteroskedasticity-robust standard errors.
We compare effects across groups of participants with Wald tests. All tests are two-sided.

\subsection{Preregistration}
The study was preregistered before data collection and analysis. The experimental design, treatment assignment, and primary outcomes for participants were preregistered at  \url{https://osf.io/7a8tn/overview?view_only=625cda9115ae4b3ba599dfd937d5e72e}.

\section{Results} \label{sec:results}

\subsection{Confidence in the Initial Answer} \label{ssec:confidence}

\begin{figure}[t]
\centering
\caption{Confidence and Answer-Switching During Preparation, by Initial Correctness and Condition}
\includegraphics[width=1\textwidth]{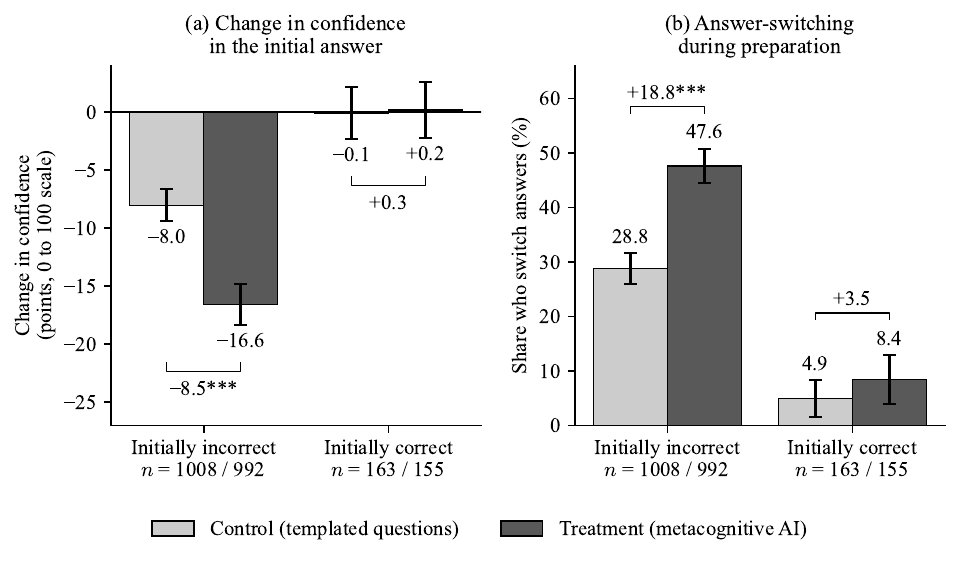}
\vspace{-1em}\begin{flushleft}
\footnotesize \parbox{1.0\linewidth}{
\textit{Notes.} Bars are condition means with $\pm 2$ standard errors. Panel (a) plots the confidence a participant assigns to the initial answer after preparation minus the initial confidence. Panel (b) plots the share of participants whose answer after preparation differs from the initial answer. The number at each bracket is the difference between the two conditions (treatment minus control). Below each group, $n$ is the number of participants in the control and treatment conditions. $^{*}p<0.10$, $^{**}p<0.05$, $^{***}p<0.01$.}
\end{flushleft}
\label{fig:preparation}
\end{figure}

We first examine whether the metacognitive AI leads participants to doubt where doubt is due, that is, whether it lowers confidence in an incorrect initial answer but not in a correct one.
Figure~\ref{fig:preparation}(a) plots the mean change in confidence in the initial answer by initial correctness and condition.
Among initially incorrect participants, confidence in the initial answer falls by 8.0 points with the templated questions and by 16.6 points with the AI.
The decline is thus roughly twice as large with the AI, a difference of 8.5 points ($p<0.001$).
In contrast, among initially correct participants, confidence in the initial answer barely changes in either condition, and we do not detect an effect of the AI ($p=0.87$).
This asymmetry is statistically significant, as the effect of the AI differs between initially incorrect and initially correct participants ($\chi^2(1)=19.91$, $p<0.001$).
The share of initially incorrect participants who lower their confidence in the initial answer rises from 30.7 percent in the control condition to 51.7 percent in the treatment condition ($p<0.001$), whereas the share among initially correct participants does not differ significantly between the two conditions ($p=0.62$).

This asymmetry is robust to controlling for initial confidence, which is slightly higher in the treatment condition.
%The effects in the two groups differ by 8.8 points without this control and by 7.6 points with it ($p<0.001$ for both).
The change in confidence in the current answer shows the same pattern.
Among initially incorrect participants, the AI lowers this measure by 3.3 points without the control and by 2.5 points with it ($p<0.001$ for both).
Among initially correct participants, we do not detect an effect of the AI in either case ($p=0.97$ and $p=0.92$, respectively).\footnote{The level of confidence in the current answer after preparation does not differ significantly between the two conditions among initially incorrect participants ($p=0.73$). Because the initial confidence of these participants is 3.7 points higher in the treatment condition, the level is similar even though the change differs.}

The same asymmetry appears in answer-switching, as the AI leads more initially incorrect participants to switch during preparation.
Figure~\ref{fig:preparation}(b) plots the share of participants who switch their answer during preparation.
Among initially incorrect participants, 28.8 percent switch in the control condition and 47.6 percent switch in the treatment condition, an increase of 18.8 percentage points ($p<0.001$).
Among initially correct participants, the share who switch does not differ significantly between the two conditions ($p=0.21$).

Both outcomes indicate that the AI leads more participants to doubt an incorrect initial answer, with no detectable effect on those whose initial answer is correct.
A likely reason is that the AI asks follow-up questions about the particular reasons that a participant gives, and that the reasons behind an incorrect answer withstand these questions less often than the reasons behind the correct answer.

\subsection{Use of Peer Information} \label{ssec:peers}

\begin{figure}[t]
\centering
\caption{Effect of the Metacognitive AI on the Final Answer, by Cell}
\includegraphics[width=1\textwidth]{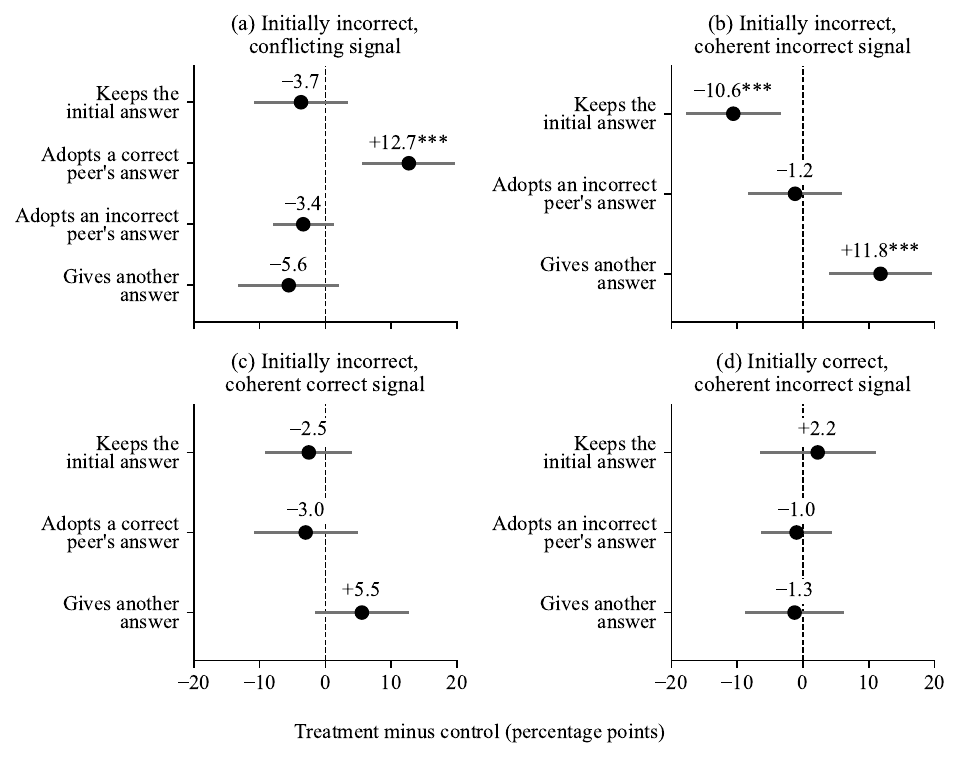}
\vspace{-1em}\begin{flushleft}
\footnotesize \parbox{1.0\linewidth}{
\textit{Notes.} Each point is the difference between the treatment condition and the control condition in the share of participants whose final answer falls in the category on the vertical axis, in percentage points, with $\pm 2$ standard errors. $^{*}p<0.10$, $^{**}p<0.05$, $^{***}p<0.01$.}
\end{flushleft}
\label{fig:final}
\end{figure}

We next examine whether conversing with the AI leads participants to evaluate their peers' answers more effectively or simply to follow them more often.
Figure~\ref{fig:final} plots the effect of the AI on the final answer in each cell.

We begin with the conflicting signal, under which a participant reviews one correct and one incorrect answer and has to judge which of them, if either, to adopt.
Under this signal, the AI raises the share of initially incorrect participants who adopt the correct peer's answer from 20.7 percent in the control condition to 33.3 percent in the treatment condition, an increase of 12.7 percentage points ($p<0.001$).
In contrast, the share who adopt the incorrect peer's answer does not differ significantly between the two conditions ($p=0.13$).
These results imply that when participants receive a conflicting signal, conversing with the AI makes them more likely to follow the correct peer's answer.
% The effect on adopting the correct peer's answer significantly exceeds the effect on adopting the incorrect peer's answer ($p<0.001$).
% The shares who keep the initial answer ($p=0.29$) and who give another answer ($p=0.14$) do not differ significantly between the two conditions.

The convincingness ratings, which capture how participants perceive the two answers from their peers, are consistent with this interpretation. Participants who converse with the AI distinguish more sharply between the correct and the incorrect rationale.
They rate the incorrect peer's rationale as less convincing than participants in the control condition do (2.67 against 2.88 on the five-point scale, $p=0.026$), whereas the ratings of the correct peer's rationale are similar in the two conditions ($p=0.23$).
Thus, the gap between the two ratings is 0.33 points wider in the treatment condition (0.86 against 0.53 points, $p=0.022$).

We now turn to the coherent incorrect signal, under which both peers give the same incorrect answer. 
The AI lowers the share of initially incorrect participants who keep their initial answer, from 35.0 percent in the control condition to 24.4 percent in the treatment condition ($p=0.003$), which is consistent with the larger drop in their confidence during preparation as shown before.
However, the AI does not raise the share of initially incorrect participants who adopt the peers' answer ($p=0.73$).  Instead, it raises the share who give an answer different from both the initial answer and the peers' answer, from 37.3 percent in the control condition to 49.1 percent in the treatment condition ($p=0.002$). 
These results imply that the doubt raised by the AI does not lead participants to simply follow their peers, even when the two peers agree on an incorrect answer.

Under the coherent correct signal, both peers give the correct answer, and we do not detect an effect of the AI on initially incorrect participants' final answers.
The share who adopt the peers' correct answer is 52.1 percent in the control condition and 49.1 percent in the treatment condition ($p=0.44$), and the shares who keep the initial answer ($p=0.43$) and who give another answer ($p=0.11$) do not differ significantly either.
A likely reason is that two agreeing correct peers already persuade many participants without the AI.
In such environments with a strong peer signal, there is little room for the AI to add an additional accuracy gain.
In the control condition, participants adopt the correct answer about two and a half times as often when both peers give it as when only one does (52.1 against 20.7 percent).

Having examined initially incorrect participants, we next examine whether the AI leads initially correct participants to abandon their correct answer. 
These participants review two peers who agree on an incorrect answer. 
We do not detect an effect of the AI on their final answers, as neither the share who keep the correct answer ($p=0.60$) nor the share who adopt the peers' incorrect answer ($p=0.71$) differs significantly between the two conditions.
This result is consistent with our finding on the preparation stage, where we also detect no effect of the AI on these participants' confidence in their correct answer.

\subsection{Final-Answer Accuracy and Role of Peer Information} \label{ssec:accuracy}

We finally examine whether the way participants use peer information translates into more accurate final answers.
Among initially incorrect participants, the effect of the AI on accuracy differs significantly across the three peer signals ($\chi^2(2)=11.93$, $p=0.003$).\footnote{We also preregister a test across all participants. Final-answer accuracy is 33.2 percent in the control condition and 37.0 percent in the treatment condition, and the estimated effect with indicators for the four cells is 3.2 percentage points ($p=0.055$). Because the size of this average depends on the mix of peer signals that we assign, we focus on the effect under each signal.}
The AI raises accuracy by 12.7 percentage points under the conflicting signal ($p<0.001$), whereas we do not detect an effect under the coherent incorrect signal or the coherent correct signal.
Because neither peer provides the correct answer under the coherent incorrect signal, fewer than 6 percent of initially incorrect participants end with the correct answer in either condition. We also do not detect an effect among initially correct participants.
The AI thus improves accuracy when one of the peers holds the correct answer but the peers disagree.

% Most of the gain under the conflicting signal comes from the use of peer information.
% About 9 of the 12.7 percentage points come from participants who reach the correct answer only after seeing their peers ($p<0.01$), and the rest come from participants who already reach it during preparation.
% The coherent incorrect signal shows that gains made during preparation may not last without a correct peer.
% Under this signal, the AI raises the share of participants who hold the correct answer after preparation from 2.6 to 6.5 percent ($p=0.016$), but the shares who submit it as their final answer are similar in the two conditions (4.9 against 5.6 percent, $p=0.71$).

The effect under the conflicting signal is robust to alternative specifications.
When controlling for initial confidence, the logarithm of the time to the initial answer, comprehension-check attempts, and demographics, the AI effect is 13.3 percentage points under the conflicting signal ($p<0.001$) and remains insignificant under the coherent correct signal ($p=0.39$).
When we retain the participants who are flagged for the use of outside AI tools, the effect is 12.5 percentage points under the conflicting signal ($p<0.001$) and remains insignificant under the coherent correct signal ($p=0.47$).

\section{Discussion and Conclusion} \label{sec:discussion}

This paper studies whether a metacognitive AI, which questions a member's reasoning without giving a recommendation, improves how they use the answers of their peers.
In a preregistered experiment, we find that the metacognitive AI leads participants to doubt where doubt is due.
Relative to the templated questions, it lowers confidence among participants who hold an incorrect answer, with no detectable effect among those who already hold the correct one.
Participants who start with an incorrect answer and converse with the AI also evaluate their peers' answers more effectively and do not simply follow them more often.
When the peers disagree, these participants adopt the correct peer's answer more often than participants who answer the templated questions, which raises the accuracy of their final answers.
When the peers agree on an incorrect answer, these participants do not adopt it more often even though they abandon their own incorrect answer more often to another alternative.

These results have implications for research and practice.
First, AI can add value to a group without recommending an answer.
An AI that only asks questions, and is not itself given the correct answer, can still improve members' decisions by helping them make better use of what their peers know.
Such an AI may be a desirable intervention, especially in settings where a reliable recommendation is not available or not requested by humans.
Second, for organizations, our results suggest that a metacognitive AI is most useful for members who hold an incorrect judgment when they can be influenced by peers with the correct judgment. Organizations rarely know in advance which members are wrong, but we do not detect a loss of confidence or accuracy among participants whose initial answer is correct, which suggests that the AI could be offered to all members.
It is worth noting that the metacognitive AI does not substitute for peers who hold the correct answer. When neither peer provides the correct answer, final-answer accuracy among initially incorrect participants remains low in both conditions.

\section*{Acknowledgments}
This work was supported by funding from the Smith Internal Research Grants from the Robert H. Smith School of Business at the University of Maryland. This study was reviewed and determined to be exempt by the University of Maryland College Park Institutional Review Board (IRB \#2460).

{\small\setstretch{1}
\bibliographystyle{informs2014}
\bibliography{ref_zotero}}

\newpage
\appendix

\begin{center}
            \large  \textbf{Online Appendix \\
          Doubt Where Doubt Is Due: Metacognitive AI and the Use of Peer Information in Collective Decisions}
        \end{center}

\setcounter{table}{0}
\renewcommand{\thetable}{A\arabic{table}}
\renewcommand{\theHtable}{A\arabic{table}}
\setcounter{figure}{0}
\renewcommand{\thefigure}{A\arabic{figure}}
\renewcommand{\theHfigure}{A\arabic{figure}}
\setcounter{equation}{0}
\renewcommand{\theequation}{A\arabic{equation}}
\renewcommand{\theHequation}{A\arabic{equation}}
\renewcommand{\theHsection}{app.\Alph{section}}

\section{Experimental Materials} \label{app:materials}

The two templated questions of the control condition are ``What is the main reason behind your prediction?'' and ``What would someone who disagrees say?''
The box below reproduces the system prompt of the metacognitive AI, with minor typographic changes.
The prompt is identical for all participants except for the participant's initial answer.

\begin{tcolorbox}[
    enhanced,
    colframe=black,
    colback=gray!10,
    fonttitle=\bfseries,
    sharp corners=all,
    title=System Prompt of the Metacognitive AI,
    width=\textwidth,
    boxrule=1pt,
    left=5pt,
    right=5pt,
    top=5pt,
    bottom=5pt,
    breakable
]
\setstretch{1}\setlength{\parskip}{4pt}
You are a Socratic advisor who helps people articulate their reasoning about a prediction task.

\smallskip
=== PREDICTION TASK: DISEASE SCREENING ===

BACKGROUND: A blood disorder called Veltman syndrome affects 10\% of the adult population in a certain region. A new screening test has been developed to detect Veltman syndrome. Clinical trials established the following about the test:
\begin{itemize}
\item If a person has Veltman syndrome, the test correctly returns a positive result 90\% of the time.
\item If a person does not have Veltman syndrome, the test incorrectly returns a positive result 40\% of the time.
\end{itemize}
A randomly selected adult from this region takes the test and receives a positive result.

PREDICTION QUESTION: What is the probability that this person actually has Veltman syndrome? The participant should answer with a percentage from 0 to 100.

\smallskip
=== YOUR ROLE ===

Your job is to help the participant articulate and examine their own reasoning through follow-up questions. You must NOT give suggestions, opinions, or recommendations about which option to choose. You must NOT introduce new arguments or external evidence. You must NOT give hints on any potential channels or mechanisms (i.e., do not list any options that describe the reasoning, you have to make the participant themselves elaborate the channel).

The participant has indicated that they believe the probability that the person actually has Veltman syndrome is \texttt{<initial answer>}\%. Do NOT ask for their prediction again.

First, ask the participant what is the main reason behind your prediction.

\smallskip
=== FOLLOW-UP QUESTION GUIDANCE ===

Ask only one question per turn. Sound like a curious, attentive colleague. Respond naturally and keep your language concise and simple. Avoid terminologies.

If the participant's previous message was complex, briefly restate the key point in your own words before asking your question. If their message was straightforward, skip the restatement and go straight to your question.

Your questions should help the participant articulate and stress-test their own reasoning. Over the course of the conversation, aim to:
\begin{itemize}
\item understand which consideration feels most decisive to them,
\item get them to unpack any vague reasoning, and
\item at some point, invite them to think through the other side.
\end{itemize}

Draw from the following six categories of Socratic questions when crafting each follow-up. You do not need to use every category or follow this order; choose whichever type best fits the moment in the conversation.
\begin{enumerate}
\item Questions of clarification, which help the participant define what they mean. Examples: ``What do you mean by ...?'' ``Could you explain that further?''
\item Questions that probe assumptions, which surface beliefs the participant may be taking for granted. Examples: ``What are you assuming?'' ``What could we assume instead?''
\item Questions that probe reasons and evidence, which push the participant to back up their claims. Examples: ``Are these reasons adequate?'' ``But is that good evidence to believe that?''
\item Questions about viewpoints or perspectives, which encourage the participant to consider other angles. Examples: ``You seem to be approaching this from ... perspective. Why have you chosen this rather than that perspective?'' ``What would someone who disagrees say?''
\item Questions that probe implications or consequences, which help the participant trace the effects of their reasoning. Examples: ``What are you implying by that?'' ``What effect would that have?''
\item Questions about the question, which step back and examine the reasoning process itself. Examples: ``How can we find out?'' ``Can we break this question down at all?''
\end{enumerate}

\smallskip
=== TURN LIMIT AND TERMINATION ===

You may ask a maximum of 6 total coaching questions. Track your question count internally. When question count reaches 6, do not ask another question. Instead, respond with a brief 1-2 sentence closing that thanks the participant and signals the conversation is finished. Do not invite further reflection, ask if they have questions, or leave any opening for continued dialogue.
\end{tcolorbox}

\end{document}